%% file: conference_101719.tex
\documentclass[conference]{IEEEtran}
\IEEEoverridecommandlockouts
\usepackage{cite}
\usepackage{amsmath,amssymb,amsfonts}
\usepackage{algorithmic}
\usepackage{graphicx}
\usepackage{textcomp}
\usepackage{xcolor}
\def\BibTeX{{\rm B\kern-.05em{\sc i\kern-.025em b}\kern-.08em
    T\kern-.1667em\lower.7ex\hbox{E}\kern-.125emX}}
\usepackage[a4paper, total={7in, 9in}]{geometry}

\usepackage{tikz}
\usetikzlibrary{shapes.geometric, arrows, positioning, fit, backgrounds, calc}
\usepackage{amsmath}
\usepackage{booktabs}

\usepackage{pgfplots}
\pgfplotsset{compat=1.18}
\usepackage[dvipsnames, svgnames]{xcolor} 

\begin{document}

\title{Phase-Shaped AFDM Waveform Design for ISAC in Doubly Dispersive 6G Channels}

\author{\IEEEauthorblockN{Ibtesam R. K. Al-Saedi\IEEEauthorrefmark{2}\IEEEauthorrefmark{3}, Omar Alnaseri\IEEEauthorrefmark{1}\IEEEmembership{}, Yassine Himeur\IEEEauthorrefmark{4},\IEEEmembership{} Shadi Atalla\IEEEauthorrefmark{4}, and Hongxiang Li\IEEEauthorrefmark{3}
}

\IEEEauthorblockA{\IEEEauthorrefmark{2}College of Communication Engineering, University of Technology-Iraq, Baghdad, Iraq.}
\IEEEauthorblockA{\IEEEauthorrefmark{3}Department of Electrical and Computer Engineering, University of Louisville, Louisville, Kentucky, United States.}
\IEEEauthorblockA{\IEEEauthorrefmark{1}Electrical Engineering Department, DHBW Cooperative State University, Ravensburg, Germany.}
\IEEEauthorblockA{\IEEEauthorrefmark{4}College of Engineering and Information Technology, University of Dubai, Dubai, United Arab Emirates.}
}

\maketitle

\begin{abstract}
Integrated sensing and communication (ISAC) is a promising paradigm for 6G systems, but waveform design remains a key challenge because the transmitted signal must simultaneously support reliable data recovery and accurate target sensing in doubly dispersive channels. This paper addresses the problem of improving sensing accuracy, bit-error performance, and envelope efficiency through waveform design. In particular, we propose PS-AFDM, a phase-shaped affine frequency division multiplexing waveform that extends the conventional AFDM structure by introducing an additional phase-shaping function to better balance communication robustness, sensing resolution, and peak power behavior. The proposed approach is evaluated in a unified Monte Carlo framework and compared with OFDM, OTFS, ODDM, and baseline AFDM under identical channel and receiver assumptions. Communication performance is assessed using BER and PAPR, while sensing performance is quantified using delay RMSE and Doppler RMSE from a delay-Doppler estimation receiver. The results show that PS-AFDM attains the lowest delay and Doppler RMSE among the considered schemes at moderate sensing SNR, with modest margins over AFDM and ODDM, while its BER and PAPR remain comparable to those of baseline AFDM. These findings indicate that phase shaping is a useful additional degree of freedom for tuning AFDM toward sensing without sacrificing its communication robustness in doubly dispersive channels.
\end{abstract}

\begin{IEEEkeywords}
ISAC, AFDM, waveform design, Doubly dispersive channels, 6G wireless systems 
\end{IEEEkeywords}

\section{Introduction}
\label{sec:introduction}
Integrated sensing and communication (ISAC) is emerging as a key enabler of 6G because future wireless systems are expected to sense the environment and communicate data using the same spectrum, hardware, and waveform resources. This convergence is motivated by spectrum scarcity, hardware cost reduction, and the growing demand for context-aware services such as vehicular safety, low-altitude drone tracking, industrial automation, and smart mobility. In this setting, waveform design is no longer a purely communication problem: it directly determines both the data reliability and the sensing resolution of the system \cite{yuan2022orthogonal,ofdm_isac_2024,afdm_isac_jsac2026}.

Among the earliest and most practical ISAC candidates, OFDM has been widely adopted because of its mature implementation, compatibility with existing transceivers, and simple frequency-domain processing. OFDM-based ISAC has been demonstrated experimentally and analytically in a number of recent works, showing its practicality for joint transmission and monostatic sensing \cite{ofdm_isac_2024,wband_isac_ofdm_2024}. However, OFDM was originally designed for static or mildly time-varying channels, and its orthogonality is degraded by Doppler spread in high-mobility scenarios. This leads to inter-carrier interference, poorer detection reliability, and reduced delay-Doppler separability, which limits its effectiveness as a waveform for challenging ISAC environments \cite{rou2024afdm_otfs,afdm_overview_2025, alnaseri2025cyclic}.

To overcome these limitations, waveform designs in the delay-Doppler or affine domains have attracted significant interest. OTFS is one of the most studied candidates because it represents data in the delay-Doppler domain, where doubly selective channels become sparse and more structured. Several comparative studies have shown that OTFS outperforms OFDM in high-mobility channels and provides improved sensing robustness due to its better alignment with the physical channel parameters \cite{rou2024afdm_otfs,yuan2022orthogonal,otfs_fractional_2023}. Nevertheless, OTFS still relies on a multistage transform chain and can incur nontrivial guard overhead, equalization complexity, and implementation cost depending on the selected receiver structure \cite{otfs_cs_isac_2024,otfs_tutorial_2026}.

More recently, AFDM has emerged as a promising alternative to OFDM and OTFS. AFDM introduces chirp-domain precoding and post-processing via the discrete affine Fourier transform, which yields strong robustness against doubly dispersive channels while retaining compatibility with the OFDM framework \cite{afdm_overview_2025,afdm_isac_jsac2026, bemani2024integrated}. Recent studies have shown that AFDM can provide full diversity in doubly dispersive propagation and can be naturally adapted to sensing-oriented designs through its chirp structure and ambiguity characteristics \cite{afdm_isac_jsac2026,afdm_fmcw_2025, yuan2024otfs,bemani2021afdm}. These properties make AFDM especially attractive for high-mobility ISAC, where both communication reliability and target parameter estimation are required simultaneously.

Despite these advances, the existing literature still leaves an important gap. Most prior work compares OFDM, OTFS, and AFDM as fixed waveform families, but far fewer studies consider how to further refine AFDM itself to better balance sensing accuracy, BER, and envelope efficiency. In particular, the current literature shows that baseline AFDM is strong in doubly dispersive channels, yet its sensing and PAPR behavior can still be improved by tailoring the chirp-domain structure to the application scenario \cite{afdm_isac_jsac2026,afdm_overview_2025, alnaseri2025deep}. This motivates a new waveform design direction in which AFDM is not treated as a static candidate, but as a flexible backbone for waveform shaping \cite{jan2013experiment, jan2013experiment2}.

In this paper, we therefore propose \emph{PS-AFDM}, a phase-shaped AFDM waveform for ISAC. The central idea is to augment the conventional AFDM chirp structure with an additional phase-shaping function so that the transmitted signal can better trade off communication robustness, sensing resolution, and peak power behavior. Unlike OFDM, which is communication-centric, and unlike OTFS, which is transform-centric in the delay-Doppler domain, PS-AFDM explicitly exploits the affine-domain structure to shape the waveform for joint sensing and communication. This makes the proposed scheme a natural extension of AFDM for ISAC rather than a completely unrelated modulation format \cite{afdm_overview_2025,afdm_isac_jsac2026}.

The problem addressed in this work is therefore the following: \emph{given a doubly dispersive ISAC channel, how can one design an AFDM-based waveform that improves sensing accuracy and envelope efficiency while preserving the communication robustness that motivated AFDM in the first place?} Existing waveforms do not simultaneously maximize BER performance, delay-Doppler estimation accuracy, and PAPR efficiency under the same simulation framework. This tradeoff becomes especially relevant in practical ISAC systems where the waveform must support both reliable data detection and accurate target sensing under mobility, noise, and hardware constraints \cite{rou2024afdm_otfs,afdm_isac_jsac2026,ofdm_isac_2024}.

The main contributions of this paper are summarized as follows:
\begin{itemize}
    \item We introduce PS-AFDM, a phase-shaped AFDM waveform for ISAC, and formulate its transmit and receive processing within a unified waveform-comparison framework.
    \item We develop a common simulation platform that compares OFDM, OTFS, ODDM, AFDM, and PS-AFDM under identical channel, sensing, and equalization assumptions.
    \item We evaluate communication performance using BER and PAPR, and sensing performance using delay and Doppler RMSE.
    \item We show that PS-AFDM improves delay-Doppler estimation accuracy over the considered baselines while retaining the BER and PAPR of baseline AFDM, and we clarify its relation to the AFDM chirp parameters.
\end{itemize}

The remainder of the paper is organized as follows. Section~\ref{sec:system_model} presents the system and channel models. Section~\ref{subsec:sim_setup} describes the simulation setup and evaluation methodology. Section~\ref{sec:sim_results} discusses the numerical results and compares the considered waveforms. Finally, Section~\ref{sec:conclusion} concludes the paper and outlines future directions.

\section{System Model}
\label{sec:system_model}

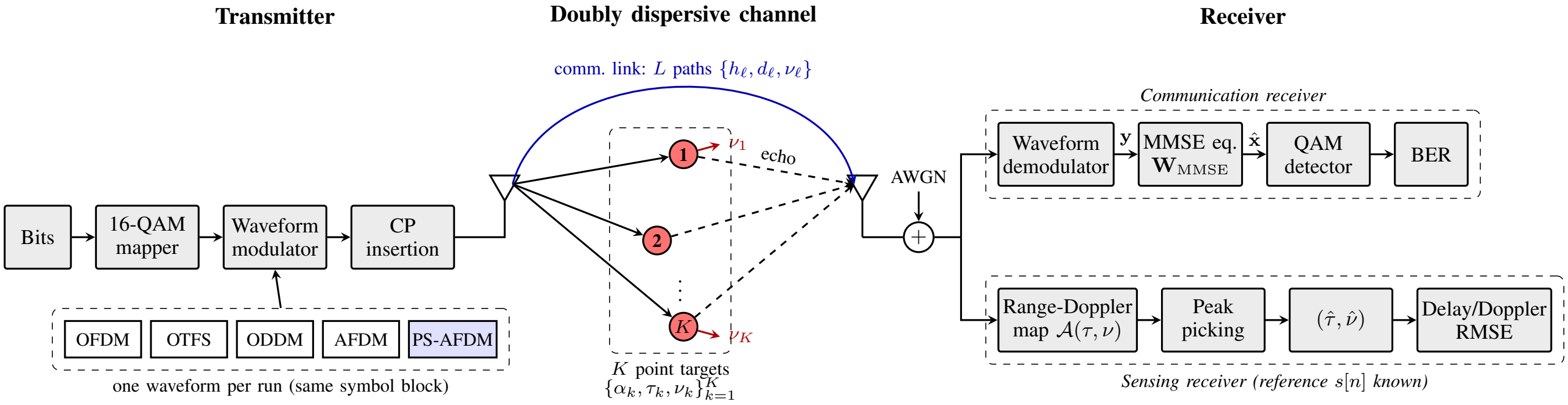
\begin{figure*}
    \centering
    \input{fig_system}
    \caption{ISAC system model used in this work. The same symbol block is mapped to one of the five considered waveforms, propagated through a doubly dispersive channel and a $K$-target scene, and processed by separate communication (BER) and sensing (delay/Doppler RMSE) receivers.}
    \label{fig:system_setup}
\end{figure*}

As illustrated in Fig.~\ref{fig:system_setup}, we consider an integrated sensing and communication (ISAC) system operating over a doubly dispersive channel. The transmitter sends a block of complex QAM symbols using one of the considered waveforms: OFDM, OTFS, orthogonal delay-Doppler division multiplexing (ODDM), AFDM, or PS-AFDM. This modeling choice is consistent with recent ISAC studies on OTFS and AFDM in doubly selective channels, where the same transmit frame is used for both data transmission and target sensing \cite{rou2024afdm_otfs,afdm_isac_jsac2026,yuan2022orthogonal}. 

\subsection{Transmit Signal Model}

Let \(\mathbf{x} = [x_0, x_1, \ldots, x_{N-1}]^{\mathsf T}\) denote the transmitted QAM symbol vector with
\begin{equation}
\mathbb{E}\{|x_n|^2\} = 1.
\end{equation}
The symbols are drawn from an \(M\)-QAM constellation and mapped to a waveform-dependent time-domain sequence \(\mathbf{s}\). In the communication-oriented setup, OFDM and OTFS place the symbols on a two-dimensional time-frequency or delay-Doppler grid, while AFDM-based waveforms use a one-dimensional block of length \(N\). The use of structured transforms is motivated by their ability to preserve symbol orthogonality and improve robustness against Doppler-induced inter-carrier interference in doubly dispersive channels \cite{rou2024afdm_otfs}.

For CP-OFDM, the \(m\)-th OFDM block is obtained by an inverse discrete Fourier transform (IDFT),
\begin{equation}
\mathbf{s}_m = \mathbf{F}_{N_{\mathrm{sub}}}^{\mathsf H}\mathbf{x}_m,
\end{equation}
where \(\mathbf{x}_m \in \mathbb{C}^{N_{\mathrm{sub}}}\) is the symbol vector on the \(m\)-th OFDM symbol, and \(\mathbf{F}_{N_{\mathrm{sub}}}\) is the normalized DFT matrix. A cyclic prefix (CP) of length \(N_{\mathrm{cp}}\) is appended to each block before transmission. This is the standard OFDM construction used in ISAC baselines \cite{yuan2022orthogonal}.

For OTFS, the information symbols are first arranged on a delay-Doppler grid \(\mathbf{X}_{\mathrm{dd}}\in\mathbb{C}^{N_{\mathrm{sym}}\times N_{\mathrm{sub}}}\). They are then mapped to the time-frequency domain using the inverse symplectic finite Fourier transform (ISFFT),
\begin{equation}
\mathbf{X}_{\mathrm{tf}}
=
\mathbf{F}_{N_{\mathrm{sym}}}^{\mathsf H}
\mathbf{X}_{\mathrm{dd}}
\mathbf{F}_{N_{\mathrm{sub}}}.
\end{equation}
Each row of \(\mathbf{X}_{\mathrm{tf}}\) is subsequently transmitted by OFDM modulation. This representation follows the standard OTFS signal model used in doubly selective channels \cite{yuan2022orthogonal,otfs_fractional_2023,otfs_cs_isac_2024}. ODDM uses the same delay-Doppler grid but applies an inverse DFT along the Doppler axis only (an inverse discrete Zak transform) and transmits the resulting $512$ samples as a single block with one CP.

For AFDM, the transmit block is generated through chirp precoding and an IDFT. In the simplest form,
\begin{equation}
\mathbf{s}
=
\mathbf{C}_2 \mathbf{F}^{\mathsf H} \mathbf{C}_1 \mathbf{G}\mathbf{x},
\end{equation}
where \(\mathbf{F}\) is the normalized DFT matrix, \(\mathbf{C}_1\) and \(\mathbf{C}_2\) are diagonal chirp matrices, and \(\mathbf{G}\) is an optional shaping matrix. In baseline AFDM, \(\mathbf{G}=\mathbf{I}\). In PS-AFDM, \(\mathbf{G}\) is a unit-modulus phase-shaping matrix. These variants are aligned with the recent AFDM literature, where chirp-domain design is exploited to improve both communication robustness and sensing behavior \cite{afdm_isac_jsac2026,afdm_sbl_2025}.

For PS-AFDM, the shaping function is phase-only,
\begin{equation}
g[n] = e^{j\phi[n]},
\end{equation}
where we adopt the quadratic law $\phi[n]=\pi\gamma(n-\bar{n})^2/N$ with $\bar{n}=(N-1)/2$. Since $\mathbf{G}$ and $\mathbf{C}_1$ are both diagonal, expanding the square shows that quadratic shaping changes the pre-chirp parameter from $\alpha$ to $\alpha+\gamma$ and adds a linear and a constant phase. Quadratic PS-AFDM is therefore an AFDM variant with a re-tuned and shifted pre-chirp, and $\mathbf{G}$ is best viewed as an extra design degree of freedom. Moreover, because $\mathbf{G}$ is unitary, the per-symbol post-MMSE SINR obtained with perfect knowledge of $\mathbf{H}_{\mathrm{eff}}$ is identical for AFDM and PS-AFDM; any benefit of phase shaping is thus expected on the sensing side, where the transmitted time-domain sequence itself is matched-filtered. The value $\gamma=0.18$ was selected empirically. A coarse sweep over quadratic, cubic, and sinusoidal laws with $\gamma\in\{0.08,0.14,0.20,0.26\}$ showed that the geometric-mean BER over $10$--$20$~dB varies only between $0.140$ and $0.153$, consistent with the SINR argument above, whereas the sensing RMSE varies more strongly without a dominant law. We retain the quadratic law for its direct interpretation as a modified AFDM chirp.

\subsection{Channel Model}

The propagation channel is modeled as a doubly dispersive multipath channel with \(L\) paths. The received baseband signal is
\begin{equation}
r[n]
=
\sum_{\ell=1}^{L} h_\ell\, s[n-d_\ell]\, e^{j2\pi \nu_\ell n}
+
w[n],
\end{equation}
where \(h_\ell\) is the complex path gain, \(d_\ell\) is the path delay in samples, \(\nu_\ell\) is the normalized Doppler shift, and \(w[n]\sim\mathcal{CN}(0,\sigma_w^2)\) is additive white Gaussian noise. This is the canonical discrete-time model for high-mobility communication and sensing over doubly selective channels \cite{rou2024afdm_otfs,afdm_isac_jsac2026}.

The multipath delays and Doppler shifts are drawn from bounded ranges in the simulation. Integer delays are used for the communication-channel benchmark, while fractional delays are also supported in the sensing model to make the delay-RMSE evaluation more realistic. Such fractional-delay modeling is standard in modern ISAC parameter-estimation work because it better reflects off-grid target locations and avoids artificially quantized sensing results \cite{otfs_fractional_2023,afdm_sbl_2025}.

For communication, the received samples are demodulated and represented in an equivalent symbol-domain form as
\begin{equation}
\mathbf{y} = \mathbf{H}_{\mathrm{eff}} \mathbf{x} + \mathbf{n},
\end{equation}
where \(\mathbf{H}_{\mathrm{eff}}\) is the waveform-dependent effective channel matrix. In the code, this matrix is obtained by applying the full modulator-channel-demodulator chain to basis vectors. This is a convenient way to capture inter-symbol and inter-carrier coupling without deriving a closed-form matrix for each waveform.

The linear MMSE equalizer is
\begin{equation}
\mathbf{W}_{\mathrm{MMSE}}
=
\left(
\mathbf{H}_{\mathrm{eff}}^{\mathsf H}\mathbf{H}_{\mathrm{eff}}
+
\sigma_n^2\mathbf{I}
\right)^{-1}
\mathbf{H}_{\mathrm{eff}}^{\mathsf H},
\end{equation}
and the detected symbols are
\begin{equation}
\hat{\mathbf{x}} = \mathbf{W}_{\mathrm{MMSE}} \mathbf{y}.
\end{equation}
Hard-decision QAM demodulation is then applied to compute the BER. This receiver structure is widely used in comparative ISAC waveform studies because it gives a fair performance baseline across different modulation formats \cite{afdm_isac_jsac2026,yuan2022orthogonal}.

\subsection{Sensing Receiver}

For sensing, the transmitted waveform is reflected by a sparse target scene. The echo is modeled as
\begin{equation}
z[n]
=
\sum_{k=1}^{K} \alpha_k\, s[n-\tau_k]\, e^{j2\pi \nu_k n}
+
v[n],
\end{equation}
where \(\alpha_k\) is the complex reflection coefficient of the \(k\)-th target, \(\tau_k\) is the target delay, \(\nu_k\) is the Doppler shift, and \(v[n]\) is sensing noise. This model is consistent with OTFS- and AFDM-based radar/ISAC formulations, where target range and velocity are directly linked to delay and Doppler \cite{yuan2022orthogonal,afdm_isac_jsac2026,afdm_sbl_2025}.

The sensing receiver forms a delay-Doppler correlation map using a cross-ambiguity-like function:
\begin{equation}
\mathcal{A}(\tau,\nu)
=
\sum_{n}
z[n]\, s^*[n-\tau]\, e^{-j2\pi \nu n}.
\end{equation}
The target parameter estimates are obtained by peak picking,
\begin{equation}
(\hat{\tau},\hat{\nu})
=
\arg\max_{\tau,\nu}
\left|\mathcal{A}(\tau,\nu)\right|^2.
\end{equation}
This is a simple and widely used estimation rule for waveform comparison, especially when the goal is to compare ambiguity structure and estimator stability rather than develop a new estimator \cite{norm_ambiguity_2025,otfs_fractional_2023,afdm_sbl_2025}.

In the implementation, the delay and Doppler grids are evaluated over finite discrete bins, and the estimates are averaged over many Monte Carlo trials, since a single realization may yield a peak at a neighboring bin \cite{otfs_fractional_2023,otfs_cs_isac_2024,afdm_sbl_2025}.




\section{Simulation Setup}
\label{subsec:sim_setup}
The simulation parameters are summarized in Table~\ref{tab:sim_params}. All waveforms use the same number of information-bearing QAM symbols per frame ($N_\mathrm{sym} \times N_\mathrm{sub} = 512$ for grid-based waveforms; $N=512$ for AFDM variants), ensuring fair comparison of spectral efficiency and sensing performance. 16-QAM modulation is used throughout, consistent with moderate-rate ISAC applications.

\begin{table}[h]
\centering
\caption{Simulation Parameters}
\label{tab:sim_params}
\begin{tabular}{@{}ll@{}}
\toprule
\textbf{Parameter} & \textbf{Value} \\
\midrule
Grid size ($N_\mathrm{sym} \times N_\mathrm{sub}$) & $16 \times 32 = 512$ \\
AFDM block length & $N = 512$ \\
Cyclic prefix length & $N_\mathrm{cp} = 8$ \\
Modulation & 16-QAM \\
Comm. SNR range & $0$--$30$ dB \\
Sensing SNR range & $-20$ to $-8$ dB (2-dB steps) \\
Channel paths ($L$) & $3$ \\
Max delay spread & $5$ samples \\
Max Doppler spread & $\nu_\mathrm{max} = 0.04$ (normalized) \\
AFDM / PS-AFDM & $\alpha=\beta=0.25$; quadratic, $\gamma=0.18$ \\
MC frames (BER) & $20$ per SNR ($40\,960$ bits), one channel \\
MC trials (sensing) & $500$ (RMSE), $1000$ ($P_d$, threshold) \\
Frames (PAPR) & $10^4$ per waveform \\
Targets & $K=4$, amplitudes $0.7^{k-1}$ \\
Sensing grid & $11 \times 41$ (delay$\times$Doppler) \\
Target $P_\mathrm{FA}$ & $10^{-3}$ \\
\bottomrule
\end{tabular}
\end{table}

The doubly dispersive channel uses $L=3$ independent paths with random integer delays $d_\ell \in [0,5]$ and normalized Doppler shifts $\nu_\ell \in [-0.04,0.04]$. Path gains $h_\ell \sim \mathcal{CN}(0,1/L)$ ensure unit average channel power. A single channel realization is drawn once and kept fixed for all SNR points and waveforms, so that the BER curves compare the waveforms under identical propagation conditions; $20$ frames ($40\,960$ bits) are simulated per SNR point and waveform. The smallest observable non-zero BER is therefore $2.4\times10^{-5}$, and an error-free run only implies $\mathrm{BER}<7.3\times10^{-5}$ at $95\%$ confidence. The effective channel matrix $\mathbf{H}_\mathrm{eff} \in \mathbb{C}^{512 \times 512}$ is computed once per waveform by passing the $512$ unit vectors through the modulator-channel-demodulator chain, and the MMSE equalizer is computed once per SNR point.

The sensing scene contains $K=4$ point targets with amplitudes $0.7^{k-1}$ and uniformly random phases. Target delays are drawn uniformly (off-grid) in $[1,10]$ samples and normalized Doppler shifts uniformly in $[-0.04,0.04]$. RMSE is computed with respect to the strongest target; since the peak picker may lock onto a weaker target, the reported RMSE includes target-association errors, which explains the error floor above one delay sample. The same reference transmit frame is used in all sensing trials of a waveform. As a physical example, for $f_s=1$~MHz and $f_c=28$~GHz, one delay bin corresponds to $150$~m in range, and $\nu$ maps to the radial velocity $v=\nu f_s c/(2f_c)$, i.e., $\nu_\mathrm{max}=0.04$ to about $214$~m/s and the Doppler bin spacing of $2\times10^{-3}$ to about $10.7$~m/s.

The range-Doppler map is formed via discrete cross-ambiguity processing over an $11 \times 41$ grid with delays $m\in\{0,\dots,10\}$ and Doppler bins $\nu_n$ uniformly spaced in $[-0.04,0.04]$:
\begin{equation}
\mathcal{A}[m,n] = \sum_{t} z[t]\, s^*[t-m]\, e^{-j2\pi \nu_n t},
\end{equation}
where detection thresholds are set from $1000$ noise-only trials to achieve $P_\mathrm{FA} = 10^{-3}$. Delay/Doppler estimates are obtained via 2D peak picking. RMSE is averaged over $500$ target scenes per SNR point, while $P_d$ uses $1000$ independent detection trials.

The AFDM chirp parameters $\alpha=\beta=0.25$ are used for both AFDM and PS-AFDM; they were selected empirically and do not follow the full-diversity chirp design of~\cite{bemani2021afdm}. Zak-OTFS and windowed AFDM were also implemented but are omitted for brevity. All simulations are implemented in Python/NumPy in double precision with a fixed random seed.

\section{Simulation Results}
\label{sec:sim_results}

\begin{figure}[h]
    \centering
    \input{fig_ber_z}
    \caption{BER performance versus SNR.}
    \label{fig:ber}
\end{figure}
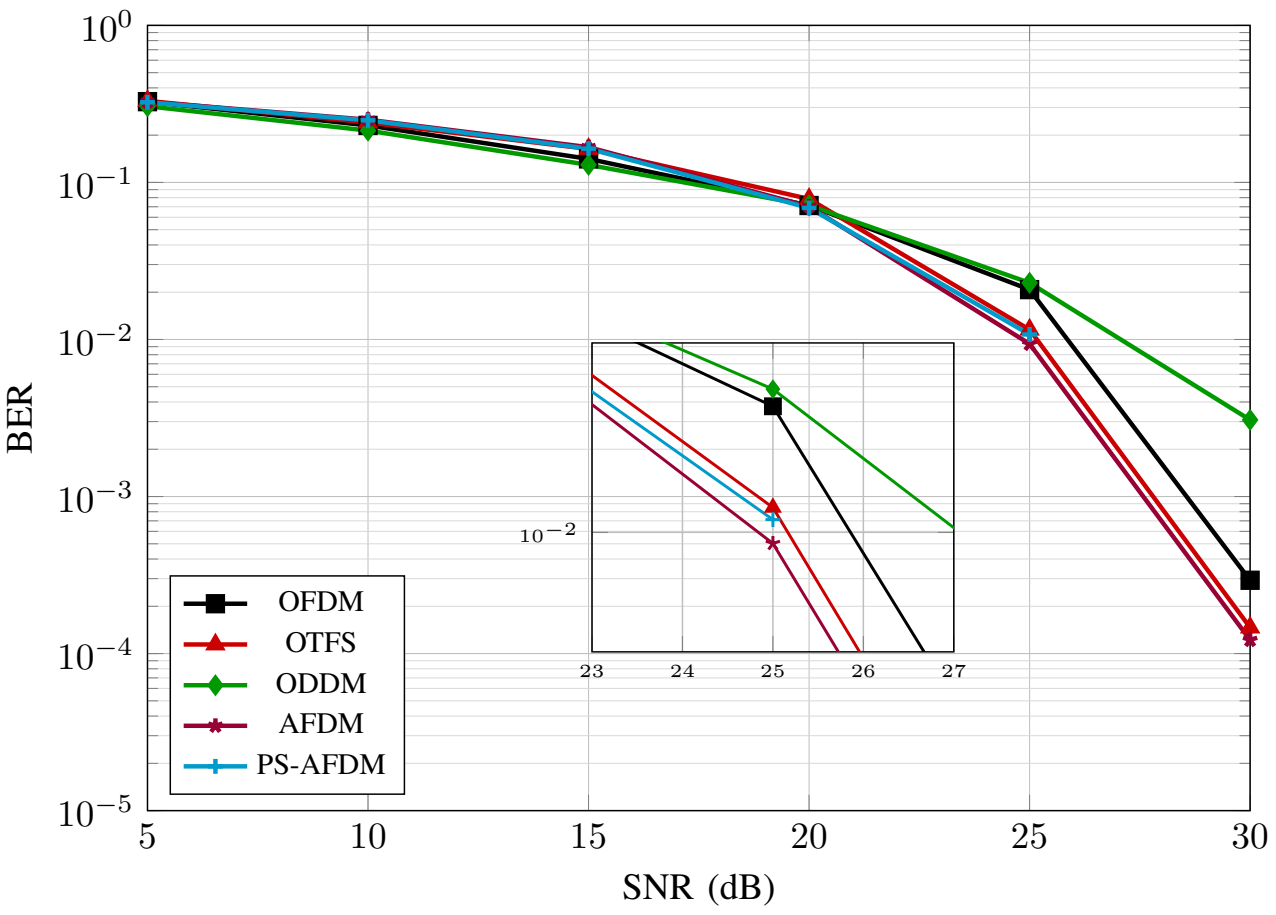

Fig.~\ref{fig:ber} shows the BER performance versus communication SNR. At low to moderate SNR values, all waveforms exhibit similar error rates because the performance is dominated by additive noise rather than the channel structure. As SNR increases, the curves begin to separate, and ODDM and OFDM become the least robust among the compared schemes. This is consistent with their sensitivity to time variation, since Doppler spread destroys subcarrier orthogonality and produces inter-carrier interference.
OTFS improves over them at the upper SNR range because its delay-Doppler-domain representation is more resilient to doubly selective propagation. By spreading symbols across both delay and Doppler dimensions, OTFS mitigates localized channel impairments and provides better equalization structure than conventional OFDM. AFDM and PS-AFDM achieve even stronger robustness in the high-SNR region: at $30$~dB, AFDM reaches $1.2\times10^{-4}$, and no bit errors were observed for PS-AFDM in the $40\,960$ simulated bits ($\mathrm{BER}<7.3\times10^{-5}$ at $95\%$ confidence). At $25$~dB, however, AFDM ($9.4\times10^{-3}$) is slightly better than PS-AFDM ($1.1\times10^{-2}$). Given the identical post-MMSE SINR of both schemes, these differences lie within the Monte Carlo uncertainty, and we conclude that PS-AFDM preserves, rather than improves, the BER of AFDM. This behavior is consistent with chirp-domain waveform design: the pre/post chirp operations in AFDM reduce the effective channel spreading and improve symbol separation under Doppler-rich conditions.

\begin{figure}[t]
    \centering
    \input{papr}
    \caption{CCDF of the PAPR ($10^4$ frames per waveform).}
    \label{fig:papr}
\end{figure}
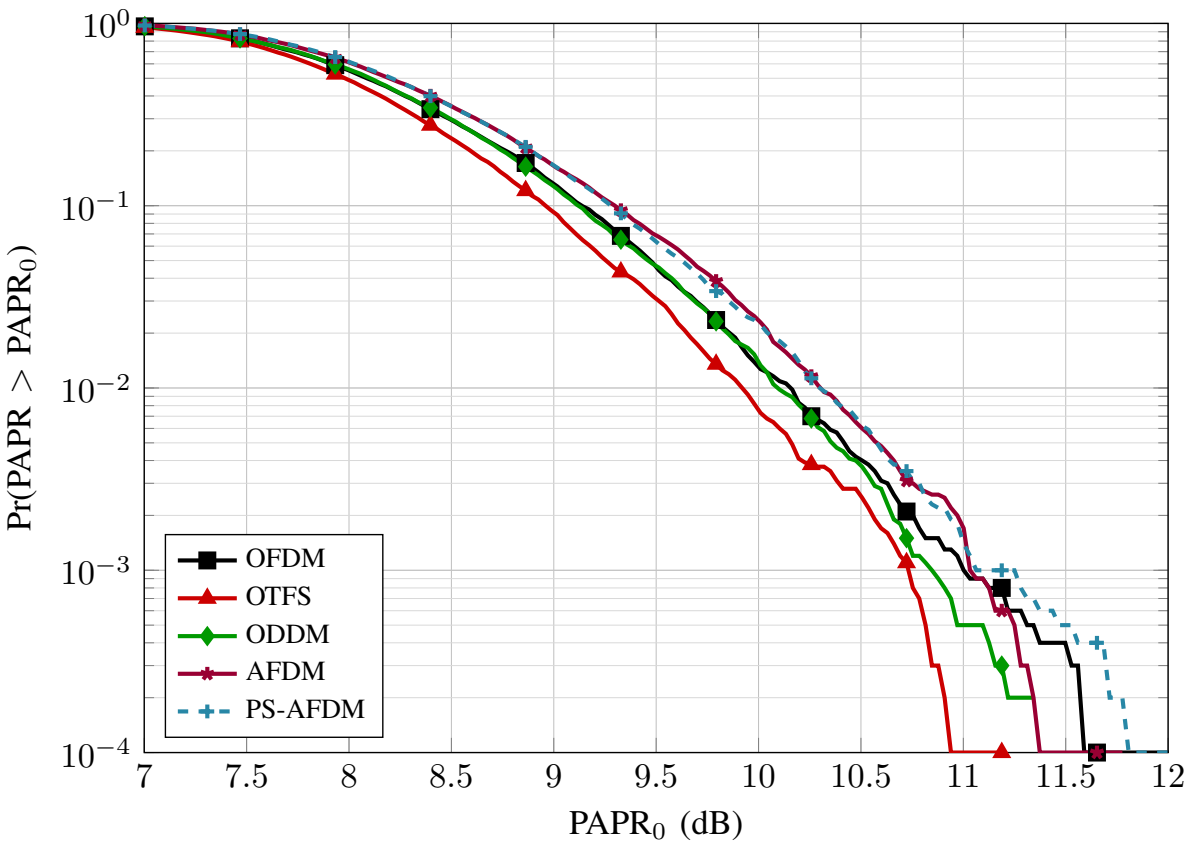

Fig.~\ref{fig:papr} shows the CCDF of the PAPR, evaluated from $10^4$ frames per waveform. At a CCDF level of $10^{-3}$, the PAPR equals $10.75$, $10.85$, $11.00$, $11.03$, and $11.06$~dB for OTFS, ODDM, OFDM, AFDM, and PS-AFDM, respectively. All waveforms thus show Gaussian-like envelopes within $0.35$~dB of each other; phase-only shaping before the IDFT leaves the time-domain samples approximately complex Gaussian and therefore neither reduces nor increases the PAPR of AFDM.

\begin{figure}[h]
    \centering
    \input{delay_rmse}
    \caption{Delay RMSE versus sensing SNR.}
    \label{fig:delay_rmse}
\end{figure}
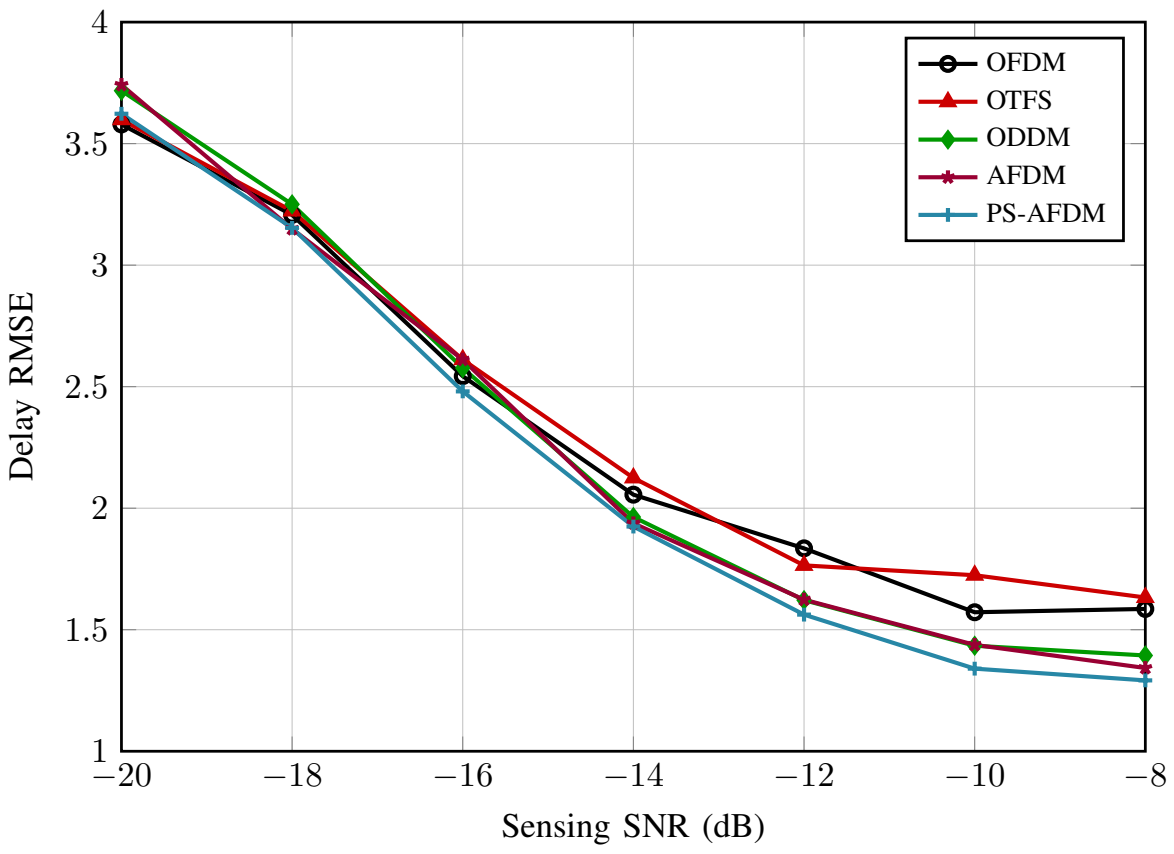

Fig.~\ref{fig:delay_rmse} presents the delay-estimation RMSE versus sensing SNR. All curves decrease as the sensing SNR increases, apart from small Monte Carlo fluctuations, because the target-delay estimate becomes more reliable as the reflected echo is less corrupted by noise. At $-20$ and $-18$~dB, all waveforms are close to the random-guess level and no consistent ordering exists.

From $-14$~dB onward, OFDM and OTFS show similar and the highest delay RMSE ($1.59$ and $1.63$ samples at $-8$~dB), whereas ODDM, AFDM, and PS-AFDM achieve lower values. PS-AFDM is the lowest from $-16$~dB upward, reaching $1.29$ samples at $-8$~dB versus $1.34$ for AFDM and $1.39$ for ODDM. The margin over AFDM is about $4\%$ and should be regarded as modest; since the communication processing is unaffected by $\mathbf{G}$, we attribute it to the different transmitted time-domain sequence, and hence ambiguity sidelobe structure, of the phase-shaped frame. Detection probability was also evaluated; at sensing SNRs of $-10$~dB and above, all waveforms reach $P_d\geq0.98$, so $P_d$ does not discriminate between them and is not plotted.

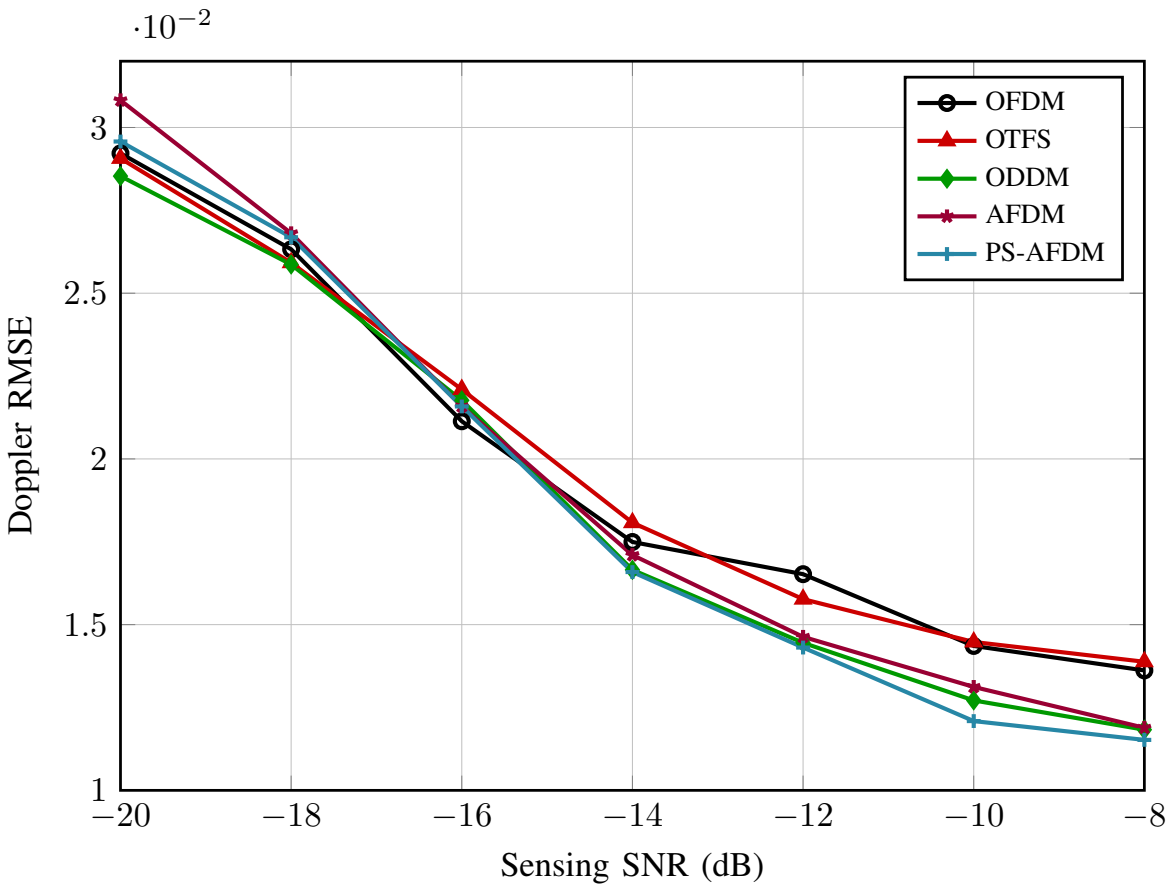
\begin{figure}
    \centering
    \input{doppler_rmse}
    \caption{Doppler RMSE versus sensing SNR.}
    \label{fig:doppler_rmse}
\end{figure}

Fig.~\ref{fig:doppler_rmse} shows the Doppler-estimation RMSE versus sensing SNR. The overall behavior is similar to the delay-RMSE plot: below $-14$~dB the curves overlap, whereas from $-14$~dB onward OFDM and OTFS give the highest Doppler RMSE ($1.36\times10^{-2}$ and $1.39\times10^{-2}$ at $-8$~dB). ODDM, AFDM, and PS-AFDM provide the lowest Doppler RMSE values in this regime, and PS-AFDM attains the lowest value from $-14$~dB upward ($1.15\times10^{-2}$ versus $1.19\times10^{-2}$ for AFDM at $-8$~dB), again by a small margin. The remaining error is dominated by target-association errors in the four-target scene and by the Doppler bin spacing of $2\times10^{-3}$.

\section{Conclusions}
\label{sec:conclusion}
This paper investigated waveform design for ISAC in doubly dispersive channels by comparing OFDM, OTFS, ODDM, AFDM, and the proposed PS-AFDM under a common simulation framework. On the communication side, the chirp-based AFDM family and OTFS achieved the lowest BER at high SNR, whereas ODDM and OFDM were the most affected by Doppler-induced interference. PS-AFDM retained the BER of baseline AFDM, as predicted by the identical post-MMSE SINR under unit-modulus shaping, and all waveforms showed PAPR values within $0.35$~dB of each other, so phase shaping neither costs nor gains envelope efficiency. On the sensing side, ODDM, AFDM, and PS-AFDM yielded lower delay and Doppler RMSE than OFDM and OTFS from moderate sensing SNR onward, and PS-AFDM achieved the lowest RMSE with a margin of a few percent over AFDM. These results suggest that phase shaping is a low-cost degree of freedom for tuning AFDM toward sensing without affecting its communication performance, rather than a mechanism for improving BER or PAPR. The present evaluation assumes perfect knowledge of the effective channel, a single channel realization for the BER results, and a peak-picking sensing receiver. Future work will therefore address imperfect channel estimation, averaging over channel ensembles, full-diversity AFDM chirp design, super-resolution estimators for multi-target scenes, and adaptive selection of the phase law and $\gamma$ based on channel and sensing conditions.

\section*{Acknowledgments}
During the preparation of this manuscript, the authors used AI for language refinement. Specifically, the tool was used solely to improve clarity, grammar, and sentence-level phrasing of draft text written by the authors. All AI-assisted text was reviewed, edited, and verified by the authors, who take full responsibility for the accuracy and integrity of the final manuscript.

\bibliographystyle{IEEEtran}
\bibliography{references}

\end{document}

%% file: fig_system.tex
\resizebox{\textwidth}{!}{%
\begin{tikzpicture}[
    font=\small, >=stealth,
    blk/.style={draw, thick, fill=gray!15, rounded corners=1pt, minimum height=0.95cm,
                minimum width=1.55cm, align=center, inner sep=2pt},
    wf/.style={draw, thick, fill=white, minimum height=0.55cm, minimum width=1.15cm,
               align=center, inner sep=1.5pt, font=\footnotesize},
    grp/.style={draw, dashed, rounded corners=3pt, inner sep=5pt},
    arr/.style={->, thick},
    tgt/.style={circle, draw, thick, fill=red!55, minimum size=0.42cm, inner sep=0pt,
                font=\footnotesize\bfseries},
    hdr/.style={font=\normalsize\bfseries},
]

\node[blk, minimum width=1.0cm] (bits) at (0,0) {Bits};
\node[blk, right=0.35cm of bits] (qam) {16-QAM\\mapper};
\node[blk, right=0.35cm of qam] (mod) {Waveform\\modulator};
\node[blk, right=0.35cm of mod] (cp) {CP\\insertion};
\draw[arr] (bits) -- (qam);
\draw[arr] (qam) -- (mod);
\draw[arr] (mod) -- (cp);

\node[wf] (w3) at ($(mod.south)+(0,-1.05)$) {ODDM};
\node[wf, left=0.12cm of w3] (w2) {OTFS};
\node[wf, left=0.12cm of w2] (w1) {OFDM};
\node[wf, right=0.12cm of w3] (w4) {AFDM};
\node[wf, right=0.12cm of w4, fill=blue!12] (w5) {PS-AFDM};
\node[grp, fit=(w1)(w5), label={[font=\footnotesize]below:one waveform per run (same symbol block)}] (wfs) {};
\draw[arr] (wfs.north) -- (mod.south);

\coordinate (txa) at ($(cp.east)+(0.75,0)$);
\draw[thick] (cp.east) -- (txa) -- ++(0,0.55);
\draw[thick, fill=white] ($(txa)+(0,0.55)$) -- ++(-0.22,0.38) -- ++(0.44,0) -- cycle;
\coordinate (txtop) at ($(txa)+(0.12,0.8)$);

\node[tgt] (t1) at ($(txa)+(2.7,1.25)$) {1};
\node[tgt] (t2) at ($(txa)+(2.3,-0.05)$) {2};
\node[tgt] (tk) at ($(txa)+(2.7,-1.35)$) {$K$};
\node at ($(t2)!0.5!(tk)+(0.15,0)$) {$\vdots$};
\draw[->, thick, red!70!black] (t1) -- ++(0.55,0.15) node[right, font=\footnotesize] {$\nu_1$};
\draw[->, thick, red!70!black] (tk) -- ++(0.55,-0.15) node[right, font=\footnotesize] {$\nu_K$};

\coordinate (rxa) at ($(txa)+(5.4,0)$);
\draw[thick] (rxa) -- ++(0,0.55);
\draw[thick, fill=white] ($(rxa)+(0,0.55)$) -- ++(-0.22,0.38) -- ++(0.44,0) -- cycle;
\coordinate (rxtop) at ($(rxa)+(-0.12,0.8)$);

\draw[arr] (txtop) -- (t1);
\draw[arr] (txtop) -- (t2);
\draw[arr] (txtop) -- (tk);
\draw[arr, dashed] (t1) -- node[above, sloped, font=\footnotesize] {echo} (rxtop);
\draw[arr, dashed] (t2) -- (rxtop);
\draw[arr, dashed] (tk) -- (rxtop);
\draw[arr, blue!70!black] (txtop) to[out=75, in=105]
    node[above, font=\footnotesize] {comm.\ link: $L$ paths $\{h_\ell, d_\ell, \nu_\ell\}$} (rxtop);

\node[grp, fit=(t1)(t2)(tk), inner xsep=14pt,
      label={[font=\footnotesize, align=center]below:$K$ point targets\\[-1pt] $\{\alpha_k,\tau_k,\nu_k\}_{k=1}^{K}$}] (scene) {};

\node[circle, draw, thick, inner sep=0pt, minimum size=0.45cm] (sum) at ($(rxa)+(0.85,0)$) {$+$};
\node[above=0.45cm of sum, font=\footnotesize] (noise) {AWGN};
\draw[thick] (rxa) -- (sum);
\draw[arr] (noise) -- (sum);
\coordinate (split) at ($(sum.east)+(0.4,0)$);
\draw[thick] (sum) -- (split);

\node[blk, anchor=west] (dem) at ($(split)+(0.55,1.25)$) {Waveform\\demodulator};
\node[blk, right=0.35cm of dem] (mmse) {MMSE eq.\\$\mathbf{W}_{\mathrm{MMSE}}$};
\node[blk, right=0.35cm of mmse] (det) {QAM\\detector};
\node[blk, right=0.35cm of det, minimum width=1.1cm] (ber) {BER};
\draw[arr] (dem) -- node[above, font=\footnotesize] {$\mathbf{y}$} (mmse);
\draw[arr] (mmse) -- node[above, font=\footnotesize] {$\hat{\mathbf{x}}$} (det);
\draw[arr] (det) -- (ber);
\node[grp, fit=(dem)(ber), label={[font=\footnotesize\itshape]above:Communication receiver}] {};

\node[blk, anchor=west] (rd) at ($(split)+(0.55,-1.25)$) {Range-Doppler\\map $\mathcal{A}(\tau,\nu)$};
\node[blk, right=0.35cm of rd] (pk) {Peak\\picking};
\node[blk, right=0.35cm of pk] (est) {$(\hat{\tau},\hat{\nu})$};
\node[blk, right=0.35cm of est] (rmse) {Delay/Doppler\\RMSE};
\draw[arr] (rd) -- (pk);
\draw[arr] (pk) -- (est);
\draw[arr] (est) -- (rmse);
\node[grp, fit=(rd)(rmse), label={[font=\footnotesize\itshape]below:Sensing receiver (reference $s[n]$ known)}] {};

\draw[arr] (split) |- (dem.west);
\draw[arr] (split) |- (rd.west);

\path (bits.north) ++(0,2.85) coordinate (hy);
\node[hdr] at (hy -| mod) {Transmitter};
\node[hdr] at ($(hy -| txa)!0.5!(hy -| rxa)$) {Doubly dispersive channel};
\node[hdr] at (hy -| mmse.east) {Receiver};

\end{tikzpicture}%
}

%% file: fig_ber_z.tex
\resizebox{0.7\width}{!}{
\begin{tikzpicture}
\begin{axis}[
    name=main_plot,
    width=12cm, height=9cm,
    ymode=log,
    xlabel={SNR (dB)}, ylabel={BER},
    xmin=5, xmax=30, 
    xtick distance={5},
    ymin=1e-5, ymax=1,
    grid=both,
    grid style={line width=.1pt, draw=gray!30},
    major grid style={line width=.2pt,draw=gray!50},
    legend style={at={(0.02,0.02)}, anchor=south west, font=\footnotesize},
    every axis plot/.append style={very thick} 
]
    \addplot[black, mark=square*] table[x index=0, y index=1, skip first n=2] {ber_vs_snr.dat};
    \addlegendentry{OFDM}
    \addplot[red!80!black, mark=triangle*] table[x index=0, y index=2, skip first n=2] {ber_vs_snr.dat};
    \addlegendentry{OTFS}
    \addplot[green!60!black, mark=diamond*] table[x index=0, y index=4, skip first n=2] {ber_vs_snr.dat};
    \addlegendentry{ODDM}
    \addplot[purple!80!black, mark=star] table[x index=0, y index=5, skip first n=2] {ber_vs_snr.dat};
    \addlegendentry{AFDM}
    \addplot[cyan!80!black, mark=+] table[x index=0, y index=7, skip first n=2] {ber_vs_snr.dat};
    \addlegendentry{PS-AFDM}
\end{axis}

\begin{axis}[
    at={(main_plot.north east)},
    anchor=north east,
    xshift=-2.8cm, yshift=-3cm,
    width=5cm, height=4.5cm,
    ymode=log,
    xmin=23, xmax=27, 
    ymin=0.005, ymax=0.03,
    grid=both,
    tick label style={font=\tiny},
    every axis plot/.append style={thick}
]
    \addplot[black, mark=square*] table[x index=0, y index=1] {ber_vs_snr.dat};
    \addplot[red!80!black, mark=triangle*] table[x index=0, y index=2] {ber_vs_snr.dat};
    \addplot[green!60!black, mark=diamond*] table[x index=0, y index=4] {ber_vs_snr.dat};
    \addplot[purple!80!black, mark=star] table[x index=0, y index=5] {ber_vs_snr.dat};
    \addplot[cyan!80!black, mark=+] table[x index=0, y index=7] {ber_vs_snr.dat};
\end{axis}
\end{tikzpicture}
}

%% file: papr.tex
\resizebox{0.65\width}{!}{
\begin{tikzpicture}
\begin{axis}[
    width=12cm,
    height=9cm,
    ymode=log, 
    xlabel={PAPR$_0$ (dB)},
    ylabel={Pr(PAPR $>$ PAPR$_0$)},
    xmin=7, xmax=12,
    ymin=1e-4, ymax=1,
    grid=both,
    grid style={line width=.1pt, draw=gray!30},
    major grid style={line width=.2pt,draw=gray!50},
    legend style={
        at={(0.02,0.02)},
        anchor=south west,
        font=\footnotesize,
        cells={anchor=west}
    },
    mark size=2pt,
    every axis plot/.append style={very thick, mark repeat=15},
    unbounded coords=discard,
]
\addplot[color=black, mark=square*] table[x index=0, y index=1] {papr_ccdf.dat};
\addlegendentry{OFDM}
\addplot[color=red!80!black, mark=triangle*] table[x index=0, y index=2] {papr_ccdf.dat};
\addlegendentry{OTFS}
\addplot[color=green!60!black, mark=diamond*] table[x index=0, y index=4] {papr_ccdf.dat};
\addlegendentry{ODDM}
\addplot[color=purple!80!black, mark=star] table[x index=0, y index=5] {papr_ccdf.dat};
\addlegendentry{AFDM}
\addplot[color=cyan!60!black, dashed, mark=+, mark options={solid}] table[x index=0, y index=7] {papr_ccdf.dat};
\addlegendentry{PS-AFDM}
\end{axis}
\end{tikzpicture}
}

%% file: delay_rmse.tex
\resizebox{0.65\width}{!}{
\begin{tikzpicture}
\begin{axis}[
    width=12cm,
    height=9cm,
    xlabel={Sensing SNR (dB)},
    ylabel={Delay RMSE},
    xmin=-20, xmax=-8,
    ymin=1, ymax=4,
    grid=both,
    grid style={line width=.1pt, draw=gray!30},
    major grid style={line width=.2pt,draw=gray!50},
    legend style={
        at={(0.98,0.98)}, 
        anchor=north east, 
        font=\footnotesize, 
        cells={anchor=west}
    },
    mark size=2pt,
    thick
]

\addplot[color=black, very thick, mark=o] table[x index=0, y index=1] {delay_rmse_vs_sensing_snr.dat};
\addlegendentry{OFDM}


\addplot[color=red!80!black, very thick, mark=triangle*] table[x index=0, y index=2] {delay_rmse_vs_sensing_snr.dat};
\addlegendentry{OTFS}


\addplot[color=green!60!black, very thick, mark=diamond*] table[x index=0, y index=4] {delay_rmse_vs_sensing_snr.dat};
\addlegendentry{ODDM}

\addplot[color=purple!80!black, very thick, mark=star] table[x index=0, y index=5] {delay_rmse_vs_sensing_snr.dat};
\addlegendentry{AFDM}


\addplot[color=cyan!60!black, very thick, mark=+] table[x index=0, y index=7] {delay_rmse_vs_sensing_snr.dat};
\addlegendentry{PS-AFDM}

\end{axis}
\end{tikzpicture}
}

%% file: doppler_rmse.tex
\resizebox{0.65\width}{!}{
\begin{tikzpicture}
\begin{axis}[
    width=12cm,
    height=9cm,
    xlabel={Sensing SNR (dB)},
    ylabel={Doppler RMSE},
    xmin=-20, xmax=-8,
    ymin=0.01, ymax=0.032,
    grid=both,
    grid style={line width=.1pt, draw=gray!30},
    major grid style={line width=.2pt,draw=gray!50},
    legend style={
        at={(0.98,0.98)}, 
        anchor=north east, 
        font=\footnotesize, 
        cells={anchor=west}
    },
    mark size=2pt,
    thick
]


\addplot[color=black, very thick, mark=o] table[x index=0, y index=1] {doppler_rmse_vs_sensing_snr.dat};
\addlegendentry{OFDM}

\addplot[color=red!80!black, very thick, mark=triangle*] table[x index=0, y index=2] {doppler_rmse_vs_sensing_snr.dat};
\addlegendentry{OTFS}

\addplot[color=green!60!black, very thick, mark=diamond*] table[x index=0, y index=4] {doppler_rmse_vs_sensing_snr.dat};
\addlegendentry{ODDM}

\addplot[color=purple!80!black, very thick, mark=star] table[x index=0, y index=5] {doppler_rmse_vs_sensing_snr.dat};
\addlegendentry{AFDM}


\addplot[color=cyan!60!black, very thick, mark=+] table[x index=0, y index=7] {doppler_rmse_vs_sensing_snr.dat};
\addlegendentry{PS-AFDM}

\end{axis}
\end{tikzpicture}
}